\documentclass[10pt,a4paper]{article}
\usepackage[T1]{fontenc}
\usepackage{lmodern,microtype}
\usepackage[a4paper,top=22mm,bottom=23mm,left=25mm,right=25mm]{geometry}
\usepackage{amsmath,amssymb,booktabs,array,tabularx}
\usepackage[numbers,sort&compress]{natbib}
\usepackage{graphicx,xcolor}
\usepackage[font=small,labelfont=bf]{caption}
\usepackage{placeins,float}
\usepackage[hidelinks]{hyperref}
\definecolor{deepteal}{HTML}{006D70}
\definecolor{inkblue}{HTML}{31587B}
\definecolor{ochre}{HTML}{A34C23}
\hypersetup{pdftitle={Selective Trend Estimation: A Spectral-Morphology-Driven Background Suppression Method for Informative Sideband Extraction},pdfauthor={Xiao-Ming Yuan},pdfkeywords={selective trend estimation, sideband extraction, spectral morphology, envelope demodulation}}
\newcommand{\ind}{\mathbf{1}}
\newcommand{\pos}[1]{\left[#1\right]_{+}}
\newcommand{\Q}{\operatorname{Q}}

\newcommand{\titletext}{Selective Trend Estimation: A Spectral-Morphology-Driven Background Suppression Method for Informative Sideband Extraction}
\title{\vspace{-1cm}\Large\bfseries\titletext}
\author{Xiao-Ming Yuan\thanks{Corresponding author. E-mail addresses
\href{mailto:eeyxm@outlook.com}{\nolinkurl{eeyxm@outlook.com}} and
\href{mailto:yuanxiaoming@mywind.com.cn}{\nolinkurl{yuanxiaoming@mywind.com.cn}}.}\\[0.4em]
\small Mingyang Smart Energy Group Co., Ltd.\\
\small Zhongshan, People's Republic of China}
\date{}
\begin{document}
\maketitle
\vspace{-1.8em}
\begin{abstract}
Informative sidebands encode modulation through the spacing of spectral components. In an occupied frequency band, weak members of a family can appear as local protrusions on a much larger continuous spectral ridge. This paper introduces selective trend estimation (STE), a framework in which a local spectral descriptor controls the policy used to estimate a removable background. A concrete implementation, local spectral kurtosis-guided STE (LSK-STE), computes the Pearson kurtosis of neighboring Fourier magnitudes and switches between a peak-preserving quantile and a more aggressive background quantile. The positive residual is combined with the measured phase to reconstruct a narrowband signal for envelope analysis. We formulate the operator, specify its boundary convention, and derive how a two-level local model connects the kurtosis decision to peak occupancy. The derivation also exposes an exact gating interpretation when the aggressive quantile equals one. Blind rotational-speed estimation of wind-turbine permanent magnet synchronous generators illustrates how recovered spacing can be checked against an independent physical quantity. The contribution of this conceptual preprint is a reproducible formulation and analysis of the selection mechanism. Its empirical accuracy, comparative performance, and operating range remain open to quantitative validation.

\end{abstract}

\section{Introduction}
Sideband families encode periodic modulation through the intervals between spectral components. In rotating machinery, those intervals can relate to rotation, gear interaction, or a defect-related excitation, and their interpretation is supported by mechanical knowledge \citep{zhou2023,randall2011}. Recovering several members of a family matters because an isolated line supplies limited evidence for a modulation interval. A practical difficulty arises when weak, narrow members lie on an occupied spectral ridge within the available analysis band. The observed magnitude may be large over much of the band, while the useful information occupies only a few bins.

Spectral background estimation provides an established starting point. In rotating machinery, \citet{matania2022} study estimators of the asynchronous spectral background for nonstationary signals. Spectroscopic baseline methods include local polynomial smoothing \citep{savitzky1964}, iterative peak clipping \citep{morhac2008}, adaptive penalized least squares \citep{zhang2010}, and selective iteratively reweighted quantile regression \citep{liu2014}. These approaches establish substantial prior art for estimating a continuous component beneath peaks. A local estimator nevertheless needs an operating policy, including its scale, weighting, or quantile. When the same band contains both locally homogeneous regions and rare protrusions, that policy can use information about the neighboring amplitude distribution.

This observation motivates selective trend estimation (STE). A descriptor of the local spectrum selects the setting of a background estimator, and positive subtraction produces candidate components for subsequent physical interpretation. Local spectral kurtosis-guided STE (LSK-STE) realizes this idea using the fourth standardized moment of nearby Fourier magnitudes and a two-quantile decision. The framework makes the decision and its consequence explicit. A fixed estimator forms a directly comparable special case, and the concrete rule can be examined without assuming that every surviving peak is informative.

Related demodulation methods weight spectral contributions for a characteristic frequency \citep{wu2024}, modify a time--frequency representation before phase-preserving reconstruction and instantaneous-frequency tracking \citep{fang2024}, or combine spectral processing with deconvolution \citep{zou2026}. The proposed contribution is the local magnitude-distribution rule that controls quantile subtraction within a selected band. Quantile estimation, background subtraction, measured-phase reconstruction, and envelope analysis each have established precedents.

This preprint presents the concept, its mathematical definition, a local occupancy interpretation, and an application path from residual spectra to PMSG speed estimation. The formulation is intended to make the method inspectable and reproducible at an early stage. Empirical comparisons and field error statistics form the next stage of the study.

\section{Problem Formulation}
Let \(x_n\) be a real vibration record of length \(N\), sampled at \(f_s\). After optional bandpass filtering and tapering, let \(X_k\) denote its discrete Fourier transform. The selected positive-frequency band lies strictly between zero and Nyquist. Relabel its \(L\) contiguous magnitudes as \(A_i\), \(1\le i\le L\), while retaining their physical frequencies and original FFT indices. A local morphological description is
\begin{equation}
 A_i=B_i+S_i+\epsilon_i. \label{eq:model}
\end{equation}
Here \(B_i\) represents a locally continuous floor or ridge, \(S_i\) a protruding component, and \(\epsilon_i\) the mismatch of this description. Magnitudes of superposed time-domain sources generally do not add. Equation~\eqref{eq:model} is consequently a description of the measured spectrum, with an operational background estimate supplied by the method.

A sideband family has several components near \(f_c+kd\), for carrier \(f_c\), positive spacing \(d\), and integer orders \(k\). Its members can be weak relative to \(B_i\) yet exceptional within a short neighborhood. The proposed operator receives a selected band and spectrum. It returns a residual whose peaks can subsequently be evaluated for interval consistency.

The premise is scale dependent. A useful neighborhood spans bins around a narrow component and remains short enough for a meaningful local description of the ridge. Leakage, speed variation during acquisition, overlapping families, and ridge slope change the local distribution. The descriptor should therefore be interpreted as evidence of spectral shape within that neighborhood.

\section{Selective Trend Estimation Framework}
For bin \(i\), let \(I_i\) contain the indices of the available centered neighborhood. Define a descriptor \(\mathcal M\), selection rule \(s\), and trend operator \(G_\theta\). STE is
\begin{align}
 m_i&=\mathcal M(\{A_j:j\in I_i\}),&
 \theta_i&=s(m_i), \label{eq:descriptor}\\
 \widehat B_i&=G_{\theta_i}(\{A_j:j\in I_i\}),&
 R_i&=\pos{A_i-\widehat B_i}, \quad [y]_+=\max(0,y).
 \label{eq:ste}
\end{align}
The selection rule may choose a parameter of one estimator or a member of a specified estimator family. A fixed \(\theta_i=\theta_0\) gives the corresponding fixed-policy background subtraction. This representation makes it possible to compare selection variables while keeping the residual definition unchanged.

\begin{figure}[H]\centering
\includegraphics[width=0.98\linewidth]{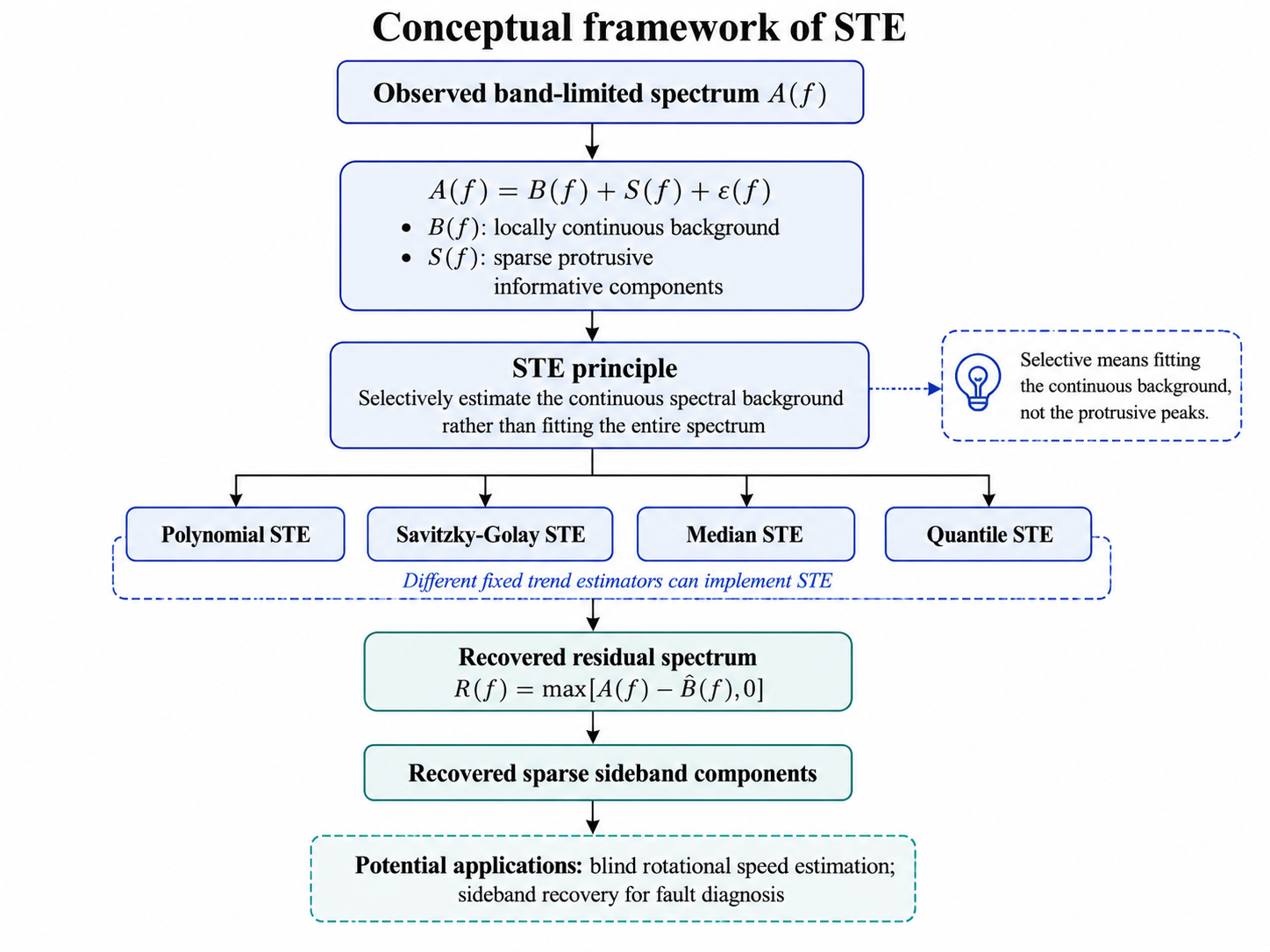}
\caption{Conceptual framework of STE. Trend operators estimate a removable background and the positive residual supplies candidate sideband components. Fixed operators provide reference policies for the selective formulation.}
\label{fig:workflow}
\end{figure}

For a local sample quantile, increasing its level raises the estimated trend and reduces the positive residual. A lower quantile therefore permits more of a protruding component to remain. A higher quantile assigns a larger portion of the window to the removable background. The meaningful design choice is which local evidence should trigger each policy. Local mean amplitude, for example, provides a level-based choice. The fourth moment used below supplies a shape-based choice that is invariant to a common positive amplitude scaling. Figure~\ref{fig:workflow} presents the STE conceptual diagram.

\begin{table}[htbp]\centering
\caption{Representative trend operators and the choices they expose within the residual formulation. The fixed operators supply controls for evaluating selective policies.}
\label{tab:operators}
\small
\begin{tabularx}{\linewidth}{@{}lXX@{}}\toprule
Operator & Setting & Question for sideband preservation\\\midrule
Polynomial fit & Degree and fit span & Does the fit follow local ridges while leaving narrow components?\\
Savitzky--Golay & Window width and degree & Is the local polynomial scale appropriate for the observed peak width?\\
Moving median & Window width & Do informative peaks occupy a sufficiently small fraction of the window?\\
Local quantile & Window width and quantile & Which part of the local amplitude distribution is assigned to background?\\
LSK-STE & Width, kurtosis threshold, two quantiles & Does the local amplitude distribution support a more conservative subtraction?\\
\bottomrule\end{tabularx}
\end{table}

\section{Local Spectral Kurtosis-Guided Selective Trend Estimation}
\subsection{Window and estimator}
Let \(\Delta f=f_s/N\) and \(w\) be the nominal width in hertz. Set \(u=\max(5,\lfloor w/\Delta f\rfloor)\), \(W=u+\ind_{\{u\ {\rm even}\}}\), and \(r=(W-1)/2\). Number the \(L\) selected magnitude bins consecutively. A full window centered on \(i\) spans \(W\) bins. Its mean and central moments are
\begin{equation}
 \bar A_i=W^{-1}\sum_{j=i-r}^{i+r} A_j,\qquad
 M_{\ell,i}=W^{-1}\sum_{j=i-r}^{i+r}(A_j-\bar A_i)^\ell .
\end{equation}
On full windows the descriptor is the sample Pearson kurtosis with uncorrected central moments,
\begin{equation}
 K_i=\begin{cases}M_{4,i}/M_{2,i}^2,& M_{2,i}>0,\\3,&M_{2,i}=0.\end{cases} \label{eq:k}
\end{equation}
The working implementation forward-fills undefined rolling estimates and then backfills any leading gap. For finite, numerically well-conditioned inputs, this copies the nearest full-window value to each band edge. The subsequent quantile uses the actual truncated window \(I_i\) at that edge. The two operations have distinct boundary conditions. A working band should span at least \(W\) bins. If there is no full-window estimate, no bin can pass the default threshold.

The term \emph{local spectral kurtosis} here denotes variation \emph{across frequency bins of one magnitude spectrum}. Classical spectral kurtosis estimates frequency-dependent fourth-order behavior of a process, often from successive short-time observations in each band. The kurtogram scans frequency and bandwidth for impulsive or nonstationary content \citep{antoni2006,antoni2007}. Equation~\eqref{eq:k} instead controls the local trend policy within a band that has already been selected.

Given \(q_p<q_b\), the rule is
\begin{align}
 q_i&=\begin{cases}q_p,&K_i>K_*,\\q_b,&K_i\le K_* \ \text{or unavailable},\end{cases}
 &\widehat B_i&=\Q_{q_i}(\{A_j:j\in I_i\}),&
 R_i&=\pos{A_i-\widehat B_i}. \label{eq:switch}
\end{align}
The quantile uses linear interpolation at rank \((|I_i|-1)q_i\) in zero-based sorted data. The defaults are \(w=10\) Hz, \(K_*=6.2\), \(q_p=0.82\), \(q_b=1\). Since the center bin belongs to \(I_i\), \(\Q_1=\max_{j\in I_i} A_j\geq A_i\). The full default operator therefore reduces exactly to
\begin{equation}
 R_i=\ind_{\{K_i>K_*\}}\pos{A_i-\Q_{0.82}(\{A_j:j\in I_i\})}. \label{eq:gate}
\end{equation}
Passing the kurtosis test permits a positive residual but does not guarantee one. Scaling all amplitudes by a common positive constant scales \(R_i\) by that constant and leaves the gate unchanged in exact arithmetic.

\begin{figure}[H]\centering
\includegraphics[width=0.98\linewidth]{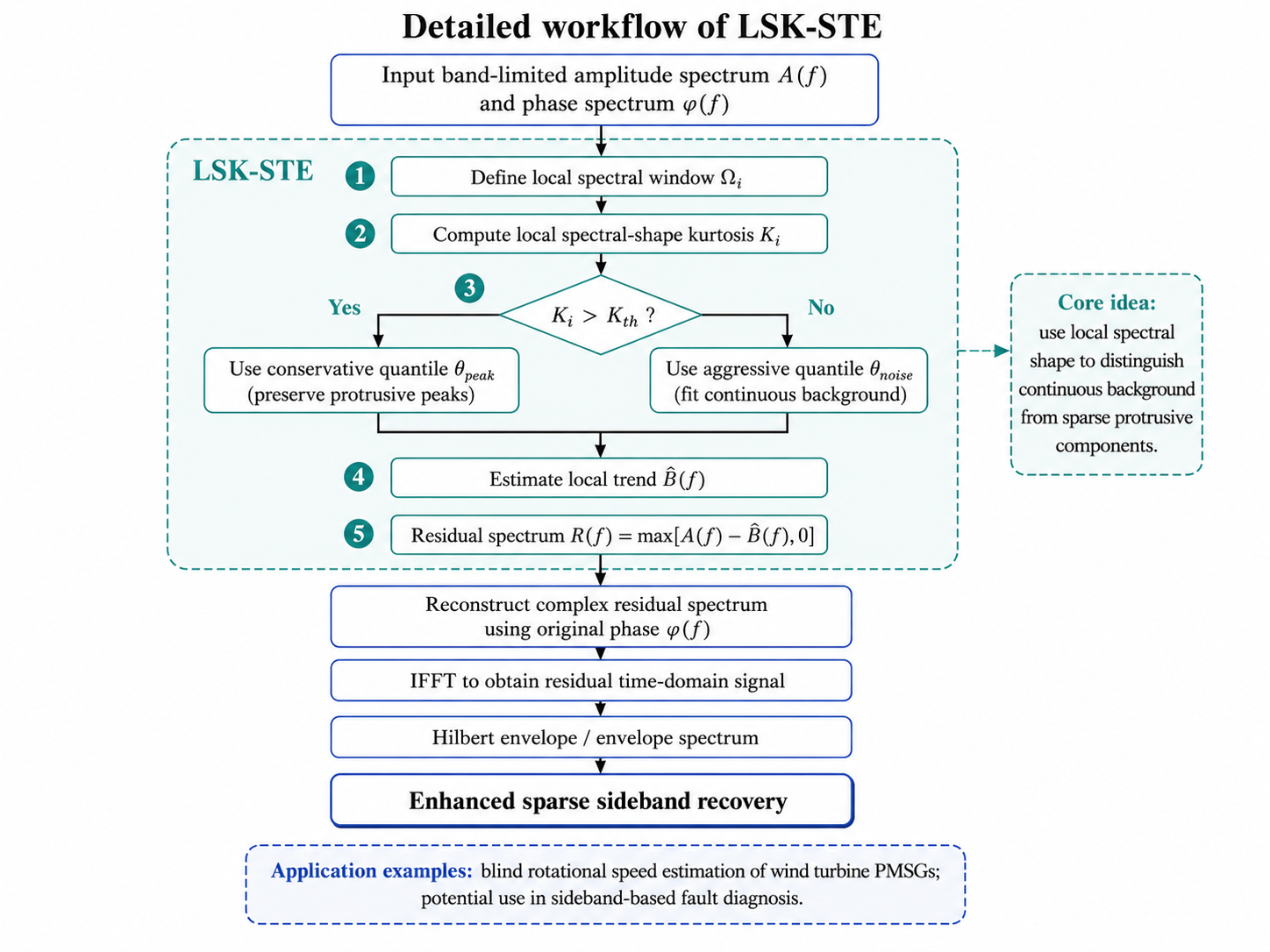}
\caption{Detailed LSK-STE workflow. Local spectral-shape kurtosis selects a quantile for trend estimation. The residual magnitude and measured phase then define the signal used in envelope analysis.}
\label{fig:lsk-workflow}
\end{figure}

Figure~\ref{fig:lsk-workflow} shows the LSK-STE flowchart. In the diagram, \(\theta_{\rm peak}\), \(\theta_{\rm noise}\), and \(K_{\rm th}\) correspond to \(q_p\), \(q_b\), and \(K_*\) in the equations. The lower stages show how the residual connects to reconstruction and demodulation.

\subsection{When a peak opens the gate}
\label{sec:occupancy}
Consider a full window with constant baseline \(b\). A fraction \(\rho\) of its bins have magnitude \(b+a\), \(a>0\), and the remaining bins have magnitude \(b\). For \(0<\rho<1\), taking the empirical moments of these two values gives
\begin{equation}
 M_2=a^2\rho(1-\rho),\qquad
 K=\frac{(1-\rho)^3+\rho^3}{\rho(1-\rho)}
 =\frac{1}{\rho(1-\rho)}-3. \label{eq:occupancy}
\end{equation}
For a minority protrusion, the default switch opens when
\(\rho<(1-\sqrt{1-4/(6.2+3)})/2\), approximately \(0.124\). Thus five high bins in a 41-bin window pass the kurtosis test on a flat baseline, whereas six do not. The amplitude increment \(a\) cancels from this calculation. Once the baseline slopes or the bins have random amplitudes, \(a\) matters through its size relative to those variations. The symmetry \(K(\rho)=K(1-\rho)\) also shows why a rare downward dip can raise the statistic. Quantile subtraction and independent physical evidence remain necessary.

\subsection{Implementation sequence}
For finite input magnitudes and a band spanning at least one full window, the magnitude operation is specified by the following steps.
\begin{enumerate}
 \item Convert the nominal width in hertz to the odd bin count \(W\).
 \item Compute the uncorrected Pearson kurtosis on centered full windows, assigning three to an exactly constant window.
 \item Forward-fill missing values and backfill the leading gap. For well-conditioned inputs this extends the nearest complete-window estimate to each band edge.
 \item At every bin, select \(q_p\) when \(K_i>K_*\) and \(q_b\) otherwise. Compute the selected quantile on the available centered window, including truncated edge windows.
 \item Subtract that quantile from the center magnitude and clip negative differences to zero. Return the trend, local kurtosis and residual for inspection.
\end{enumerate}
The example settings \(w=10\) Hz, \(K_*=6.2\), \(q_p=0.82\), and \(q_b=1\) document the supplied implementation. Their transfer to a new spectrum depends on frequency resolution, peak width, and background variation. In particular, specifying a nominal width alone gives no universal guarantee about which physical family will survive.

\section{Application to Blind Speed Estimation of Wind Turbine PMSGs}
\begin{figure}[H]\centering
\includegraphics[width=0.98\linewidth]{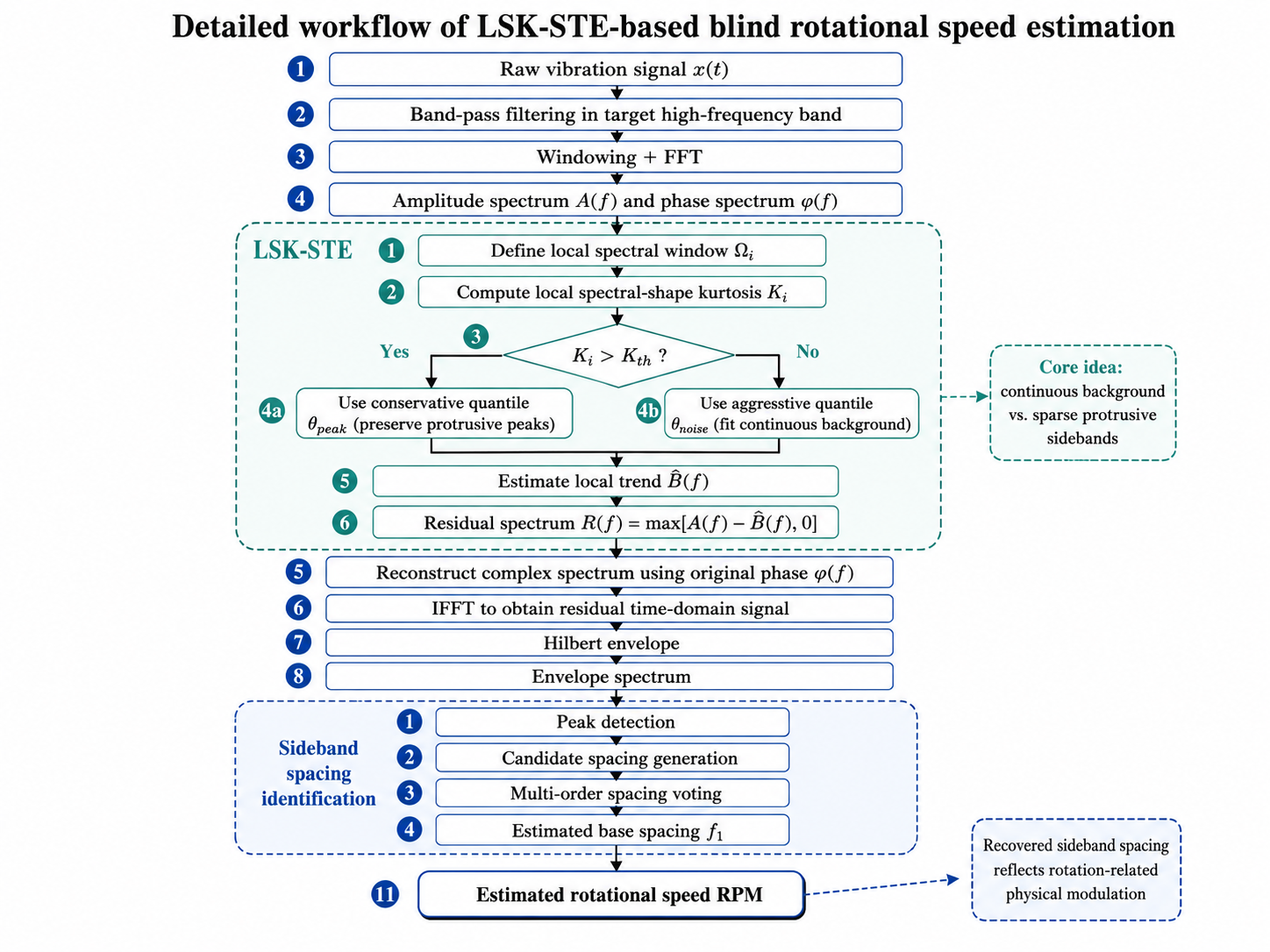}
\caption{Workflow for blind rotational-speed estimation using LSK-STE. The estimated base spacing is converted to shaft speed using an independently established machine-configuration relationship.}
\label{fig:speed-workflow}
\end{figure}

Figure~\ref{fig:speed-workflow} presents the detailed workflow for the PMSG application. The STE decision occupies one module within a sequence from vibration acquisition to a spacing-based speed estimate. The subsequent equations specify the reconstruction and interval steps represented in the diagram.

\subsection{Phase-preserving reconstruction and demodulation}
The supplied implementation uses a fourth-order Butterworth bandpass design applied forward and backward, followed by a symmetric Hann window. For the resulting FFT, write \(X_i=A_i e^{\mathrm{i}\phi_i}\). Replace the positive-band magnitudes with \(R_i\), retain \(\phi_i\), set out-of-band coefficients to zero, and fill the negative band by complex conjugation. The real inverse transform \(\tilde x_n\) gives
\begin{equation}
 e_n=|\tilde x_n+\mathrm{i}\mathcal{H}(\tilde x)_n|,\qquad
 E_\ell=\frac{2}{N}\left|{\rm DFT}(e)_\ell\right| . \label{eq:env}
\end{equation}
The peak search excludes DC. There is no second taper on the envelope. The phase is the phase of the \emph{filtered, tapered} record. Changing magnitudes can materially change its time envelope.

To see why pair spacing may survive the inverse transform, write a narrowband analytic signal as \(z(t)=\sum_j c_j e^{2\pi\mathrm{i} f_jt}\). In \(|z(t)|^2\) each cross term \(c_jc_k^*e^{2\pi\mathrm{i}(f_j-f_k)t}\) occurs at a difference frequency. An arithmetic family produces repeated differences at multiples of \(d\). The implementation takes \(|z|\), whose square root relationship to \(|z|^2\) changes the amplitudes and can generate further harmonics. Unrelated lines also produce differences. The vote below compares gaps \emph{between envelope-spectrum peaks}, a second operation with its own ambiguities.

\subsection{Spacing votes and kinematic conversion}
In \(0<f\leq650\) Hz, retain peaks having prominence at least \(0.03\max E_\ell\) in the search band. Keep up to six by amplitude and sort their frequencies \(p_1<\dots<p_J\). Form three \emph{lists} \(D_h=(p_{k+h}-p_k)_{k=1}^{J-h}\) for \(h=1,2,3\), empty when \(J\le h\). Concatenate \(D_1,D_2\) to generate candidate bases \(c\in[1,138]\) Hz. Votes come from all three lists, with repeated differences counted each time. At order \(m\) the tally is
\begin{equation}
 v_m(c)=\sum_{h=1}^{3}\sum_{d'\in D_h}
            \ind_{\{|d'-mc|\leq 0.03mc\}},\qquad 1\le m\le5. \label{eq:votes}
\end{equation}
Accumulate in increasing order and stop at the first zero count with \(m>1\). Accept a result if the best accumulated score is at least four. Average all maximizing \emph{candidate entries}, preserving multiplicity. Tied incompatible bases can yield a mean that matches neither interval. These repeated, overlapping gaps are dependent observations, so a score of four has no general false-alarm interpretation. An empty candidate list leaves the spacing undefined. The supplied exploratory source requires an explicit guard at this point to avoid taking the maximum of an empty score list.

For a PMSG with an independently established electromagnetic order \(C_{\rm em}\), a candidate spacing \(\hat d\) corresponds to \(\hat n=60\hat d/C_{\rm em}\) rpm. Air-gap force harmonics can excite the generator structure, with frequencies that depend on rotation and geometry \citep{semken2015}. The order of an observed family must be established for the particular generator configuration. Here \emph{blind} concerns access to speed measurements during estimation. The target band and order come from machine knowledge. Tacholess estimators can alternatively track an instantaneous trajectory or extract a different harmonic family \citep{peeters2019,fang2024,bruinsma2025}. The present implementation reports a single estimate for a record. Its applicability depends on confirming that the recovered family follows the chosen electromagnetic order across the relevant operating conditions.

\section{Discussion and Validation Path}
\subsection{Interpretation and scope}
The local fourth moment measures rare deviations within the selected magnitude neighborhood. A small number of unusually high amplitudes can produce a large value, which motivates a less aggressive local quantile. Rare downward deviations can also raise kurtosis, and a narrow interference line can resemble an informative peak. Positive subtraction determines which amplitudes survive, while interval analysis and physical priors determine how those survivors are interpreted.

Continuity must be assessed in the observed record. A noise process can have a smooth expected spectrum while its single-record FFT magnitude fluctuates strongly. The shape premise is therefore most direct for spectra containing locally continuous ridges and protrusions with a suitable width contrast. A change in the descriptor threshold cannot by itself establish that this premise holds for a given class of machinery.

The residual is task oriented. Its amplitude has been altered by subtraction and clipping, so fault severity or source energy cannot be inferred from residual magnitude without a separate calibration. Its immediate role is to supply candidates for a spacing measurement. The retained phase supports reconstruction, while the modified magnitude changes the reconstructed waveform and envelope.

\subsection{Window scale and limitations}
For a fixed record length, the frequency resolution determines how many bins represent a given physical width. A width specified in hertz makes the window convention explicit across acquisition settings. Speed drift and taper-induced leakage increase the occupied width of a component, potentially changing its kurtosis class. A highly curved or sloped background can also dominate the local moments. The two-level calculation in Section~\ref{sec:occupancy} isolates the occupancy effect under a flat background and gives an interpretation of the threshold.

At \(q_b=1\), a bin assigned to the background branch is removed exactly. This supports strong rejection but makes preservation dependent on the descriptor. Broad components, dense families, and weak protrusions on a changing ridge may be suppressed along with background. The target band also remains an input, and a known physical relationship is needed to interpret any returned interval. These dependencies define the operating questions for empirical work.

\subsection{Quantitative evaluation}
A subsequent evaluation can first compare magnitude operators using identical phase reconstruction, envelope settings, peak detection, and spacing voting. Fixed \(q_p\), fixed \(q_b\), and a mean-guided two-quantile policy give direct controls for the selection mechanism. Established background estimators and appropriate tacholess methods then test its value in a broader processing chain. Parameters should be selected on records independent of the final comparison.

For the PMSG application, the independent reference must identify the shaft, acquisition interval, temporal resolution, and units. The configuration coefficient must be established before scoring. Reporting the fraction of all records with a valid return alongside errors among returned estimates shows both coverage and accuracy. Target-absent or interference-only cases can expose plausible but physically incorrect intervals. Multiple records and operating conditions are needed to assess parameter transfer, including broad peaks, strong background occupancy, and appreciable speed change.

An initial conceptual formulation can be assessed by its definitions and deductions. Quantitative claims about improved sideband recovery, rotational-speed accuracy, robustness, or deployment efficiency require the corresponding measurements. Those claims remain questions for subsequent versions of this study.

\section{Conclusion}
Selective trend estimation expresses spectral background suppression as a local policy decision followed by trend estimation and positive subtraction. LSK-STE instantiates that decision using the Pearson kurtosis of neighboring Fourier magnitudes to select a sample quantile. The resulting definition exposes both the scale dependence of the descriptor and the exact gating behavior of its default aggressive branch. A two-level local model connects the decision to the fraction of bins occupied by a protrusion. Phase-preserving reconstruction and envelope analysis then provide an application path to modulation-spacing estimation. The PMSG speed relationship supplies an independent quantity against which that interpretation can be tested. The formulation invites quantitative study of when the local morphology premise holds and how reliably it preserves complete informative families.

\section*{Data Availability Statement}
This conceptual manuscript specifies the estimator, processing sequence, and analytical example. Field vibration records, reference-speed measurements, and proprietary machine parameters are not distributed with this version. Empirical accuracy and comparative performance are left for subsequent validation.

\section*{Use of generative AI}
OpenAI ChatGPT (Codex) assisted with drafting and revising the manuscript, translating the supplied signal-processing implementation into mathematical notation, identifying literature, and arranging the supplied research diagrams. The author is responsible for checking the technical content and references before publication.

\bibliographystyle{unsrtnat}
\bibliography{references}

\begin{thebibliography}{15}
\providecommand{\natexlab}[1]{#1}
\providecommand{\url}[1]{\texttt{#1}}
\expandafter\ifx\csname urlstyle\endcsname\relax
  \providecommand{\doi}[1]{doi: #1}\else
  \providecommand{\doi}{doi: \begingroup \urlstyle{rm}\Url}\fi

\bibitem[Zhou et~al.(2023)Zhou, Chen, He, Wang, and Peng]{zhou2023}
Peng Zhou, Shiqian Chen, Qingbo He, Dong Wang, and Zhike Peng.
\newblock Rotating machinery fault-induced vibration signal modulation effects:
  A review with mechanisms, extraction methods and applications for diagnosis.
\newblock \emph{Mechanical Systems and Signal Processing}, 200:\penalty0
  110489, 2023.
\newblock \doi{10.1016/j.ymssp.2023.110489}.

\bibitem[Randall and Antoni(2011)]{randall2011}
Robert~B. Randall and J{\'e}r{\^o}me Antoni.
\newblock Rolling element bearing diagnostics---{A} tutorial.
\newblock \emph{Mechanical Systems and Signal Processing}, 25\penalty0
  (2):\penalty0 485--520, 2011.
\newblock \doi{10.1016/j.ymssp.2010.07.017}.

\bibitem[Matania et~al.(2022)Matania, Klein, and Bortman]{matania2022}
Omri Matania, Renata Klein, and Jacob Bortman.
\newblock Algorithms for spectrum background estimation of non-stationary
  signals.
\newblock \emph{Mechanical Systems and Signal Processing}, 167:\penalty0
  108551, 2022.
\newblock \doi{10.1016/j.ymssp.2021.108551}.

\bibitem[Savitzky and Golay(1964)]{savitzky1964}
Abraham Savitzky and Marcel J.~E. Golay.
\newblock Smoothing and differentiation of data by simplified least squares
  procedures.
\newblock \emph{Analytical Chemistry}, 36\penalty0 (8):\penalty0 1627--1639,
  1964.
\newblock \doi{10.1021/ac60214a047}.

\bibitem[Morh{\'a}{\v c} and Matou{\v s}ek(2008)]{morhac2008}
Miroslav Morh{\'a}{\v c} and Vladislav Matou{\v s}ek.
\newblock Peak clipping algorithms for background estimation in spectroscopic
  data.
\newblock \emph{Applied Spectroscopy}, 62\penalty0 (1):\penalty0 91--106, 2008.
\newblock \doi{10.1366/000370208783412762}.

\bibitem[Zhang et~al.(2010)Zhang, Chen, and Liang]{zhang2010}
Zhi-Min Zhang, Shan Chen, and Yi-Zeng Liang.
\newblock Baseline correction using adaptive iteratively reweighted penalized
  least squares.
\newblock \emph{Analyst}, 135\penalty0 (5):\penalty0 1138--1146, 2010.
\newblock \doi{10.1039/B922045C}.

\bibitem[Liu et~al.(2014)Liu, Zhang, Sousa, Chen, Ouyang, Wei, Liang, Chen, and
  Zhang]{liu2014}
Xinbo Liu, Zhimin Zhang, Pedro F.~M. Sousa, Chen Chen, Meilan Ouyang, Yangchao
  Wei, Yizeng Liang, Yong Chen, and Chaoping Zhang.
\newblock Selective iteratively reweighted quantile regression for baseline
  correction.
\newblock \emph{Analytical and Bioanalytical Chemistry}, 406\penalty0
  (7):\penalty0 1985--1998, 2014.
\newblock \doi{10.1007/s00216-013-7610-x}.

\bibitem[Wu et~al.(2024)Wu, Tong, Xie, Wang, Huang, and Wu]{wu2024}
Kelin Wu, Weiqi Tong, Jianghui Xie, Feiyang Wang, Bin Huang, and Dazhuan Wu.
\newblock Optimal weighted envelope spectrum: An enhanced demodulation method
  for extracting specific characteristic frequency of rotating machinery.
\newblock \emph{Mechanical Systems and Signal Processing}, 211:\penalty0
  111165, 2024.
\newblock \doi{10.1016/j.ymssp.2024.111165}.

\bibitem[Fang et~al.(2024)Fang, Zhang, Yao, Wang, and Wang]{fang2024}
Zhiwen Fang, Jiaxin Zhang, Linhu Yao, Hongwei Wang, and Hongli Wang.
\newblock Improved spectral amplitude modulation for tacholess estimation of
  rotation speed.
\newblock \emph{Measurement}, 236:\penalty0 115056, 2024.
\newblock \doi{10.1016/j.measurement.2024.115056}.

\bibitem[Zou et~al.(2026)Zou, Zhou, Dai, Wang, Wang, Zhu, and Li]{zou2026}
Mingheng Zou, Bin Zhou, Minglu Dai, Bubin Wang, Yijing Wang, Denghao Zhu, and
  Fudong Li.
\newblock An adaptive signal processing framework for fault diagnosis:
  Intelligent spectral optimization for robust weak periodic feature extraction
  from vibration signals.
\newblock \emph{Digital Signal Processing}, 176:\penalty0 106055, 2026.
\newblock \doi{10.1016/j.dsp.2026.106055}.

\bibitem[Antoni(2006)]{antoni2006}
J{\'e}r{\^o}me Antoni.
\newblock The spectral kurtosis: A useful tool for characterising
  non-stationary signals.
\newblock \emph{Mechanical Systems and Signal Processing}, 20\penalty0
  (2):\penalty0 282--307, 2006.
\newblock \doi{10.1016/j.ymssp.2004.09.001}.

\bibitem[Antoni(2007)]{antoni2007}
J{\'e}r{\^o}me Antoni.
\newblock Fast computation of the kurtogram for the detection of transient
  faults.
\newblock \emph{Mechanical Systems and Signal Processing}, 21\penalty0
  (1):\penalty0 108--124, 2007.
\newblock \doi{10.1016/j.ymssp.2005.12.002}.

\bibitem[Semken et~al.(2015)Semken, Nutakor, Mikkola, and
  Alexandrova]{semken2015}
R.~Scott Semken, Charles Nutakor, Aki Mikkola, and Yulia Alexandrova.
\newblock Lightweight stator structure for a large diameter direct-drive
  permanent magnet synchronous generator intended for wind turbines.
\newblock \emph{IET Renewable Power Generation}, 9\penalty0 (7):\penalty0
  711--719, 2015.
\newblock \doi{10.1049/iet-rpg.2014.0391}.

\bibitem[Peeters et~al.(2019)Peeters, Lecl{\`e}re, Antoni, Lindahl, Donnal,
  Leeb, and Helsen]{peeters2019}
C{\'e}dric Peeters, Quentin Lecl{\`e}re, J{\'e}r{\^o}me Antoni, Peter Lindahl,
  John Donnal, Steven Leeb, and Jan Helsen.
\newblock Review and comparison of tacholess instantaneous speed estimation
  methods on experimental vibration data.
\newblock \emph{Mechanical Systems and Signal Processing}, 129:\penalty0
  407--436, 2019.
\newblock \doi{10.1016/j.ymssp.2019.02.031}.

\bibitem[Bruinsma et~al.(2025)Bruinsma, Geertsma, Loendersloot, and
  Tinga]{bruinsma2025}
Sietze Bruinsma, Rinze Geertsma, Richard Loendersloot, and Tiedo Tinga.
\newblock Automated tacholess rotational speed estimation on asynchronous
  motors for improved vibration analysis.
\newblock \emph{Results in Engineering}, 27:\penalty0 106475, 2025.
\newblock \doi{10.1016/j.rineng.2025.106475}.

\end{thebibliography}
\end{document}